\documentclass[
  aps,
  prl,
  reprint,
  longbibliography,
  amsmath,
  amssymb,
  floatfix
]{revtex4-2}

\usepackage[english]{babel}
\usepackage[utf8]{inputenc}
\usepackage{microtype}
\usepackage{graphicx}
\usepackage{mathtools}
\usepackage{bm}
\usepackage{bbm}
\usepackage{xcolor}
\usepackage[breaklinks=true,colorlinks=true,linkcolor=blue,urlcolor=blue,citecolor=blue]{hyperref}

\newcommand{\dNEGF}{\ensuremath{\delta\mathrm{NEGF}}}
\newcommand{\dTPP}{\ensuremath{\delta\mathrm{TPP}}}

\newcommand{\Nb}{\ensuremath{N_{\mathrm b}}}
\newcommand{\Ns}{\ensuremath{N_{\mathrm s}}}
\newcommand{\Nt}{\ensuremath{N_{\mathrm t}}}
\newcommand{\Tr}{\operatorname{Tr}}

\begin{document}

\title{Towards accurate simulation of large strongly correlated finite quantum systems}

\author{Jan-Philip Joost}
\author{Erik Schroedter}
\author{Michael Bonitz}
\email{bonitz@physik.uni-kiel.de}
\affiliation{Institute for Theoretical Physics and Astrophysics,
Kiel University, 24098 Kiel, Germany}
\affiliation{Kiel Nano, Surface and Interface Science KiNSIS,
Kiel University, Kiel, Germany}

\date{\today}

\begin{abstract}
Accurately predicting the real-time dynamics of strongly correlated quantum systems remains a central challenge in many-body physics. This applies to finite systems as well as to emergent phenomena in macroscopic systems, whose modeling requires sufficiently large finite systems to resolve the relevant physical length scales.
Nonequilibrium Green functions (NEGF) provide a powerful and systematic framework to address these problems
but they are extremely costly with regard to computer time and memory -- which severely restricts the system size --, and they may
become numerically unstable at strong coupling.
%
Here we present \dNEGF{}---a unified fluctuation-based theory---that overcomes these problems. The key is a factorization of two-particle correlations into products of single-particle fluctuation factors that preserves the  positive-semidefiniteness of the relevant density matrices. 
Using $T$-matrix self-energies, we demonstrate numerically stable relaxation in strongly coupled Hubbard systems with $U/J$ as large as $20$.
We further simulate the expansion of up to 2514 fermions on a $101\times101$ Hubbard lattice, revealing a correlation-induced suppression of expansion along the lattice axes that becomes increasingly pronounced with the initial cloud size. This finding illustrates the potential of $\delta$NEGF to uncover emergent many-body phenomena on previously inaccessible spatial scales.

\end{abstract}

\maketitle

Strong correlations can qualitatively reshape transport and relaxation in quantum systems driven out of equilibrium. These processes are central to ultrafast dynamics in quantum materials~\cite{caruso_jpmat_25}, nonequilibrium experiments with ultracold atoms~\cite{schneider_fermionic_2012,brown_bad_2019}, attosecond electron dynamics in molecules~\cite{Nisoli_2017}, and warm dense matter physics~\cite{vorberger_wdm_26}, 
and their theoretical description requires to go beyond 
mean-field models. Extending the simulation of correlations to large \textit{finite} systems, such as molecular complexes~\cite{Calegari_2014,Woerner_2017}, confined atomic clouds~\cite{schneider_fermionic_2012,xu_cryogenic_2025},  graphene-nanoribbon heterostructures~\cite{rizzo_topological_2018,joost_19_nanolett}, and quantum simulators \cite{Shi2024,xu_cryogenic_2025} is particularly demanding, and the cost 
grows rapidly with the size of the single-particle basis, while boundaries and spatial inhomogeneity limit the use of translational symmetry.

Finite quantum systems out of equilibrium have been simulated using e.g., real-time QMC \cite{werner_realtime_2009}, DMRG \cite{schollwoeck_2004, schluenzen_prb17}, time-dependent DFT \cite{verdozzi_PhysRevLett.101.166401,Maitra_2017}, 
and nonequilibrium Green functions (NEGF) where the latter allow for an accurate treatment of strong correlations beyond 1D systems~\cite{schluenzen_prb16,
balzer_doublon_2018}. NEGF treat dynamical correlations  within a systematic diagrammatic framework \cite{keldysh_diagram_1964,kadanoff_quantum_1962,   stefanucci_nonequilibrium_2013,balzer-book}, 
however, their application to large finite systems requires overcoming three connected obstacles.
\textit{First}, conventional two-time propagation has a  computer runtime that is cubic in the number of time steps. The G1--G2 scheme \cite{schluenzen_prl_20,joost_prb_20}
 which is based on the Hartree--Fock generalized Kadanoff--Baym ansatz (HF-GKBA)~\cite{lipavsky_generalized_1986,hermanns_hubbard_2014} 
 achieves time-linear propagation. 
 However, it propagates a \textit{two-particle} (rank-four) correlation tensor requiring $\mathcal O(\Nb^4)$ memory for $\Nb$ basis states~\cite{bonitz_pssb23}. Therefore, finite, space-resolved calculations with dynamical self-energies have been limited to $\Nb\sim150$ \cite{borkowski_pss_22,pavlyukh_time-linear_2022,Brezinova2024,joost_prr_25}. 
\textit{Second}, the HF-GKBA and the G1-G2 scheme become numerically unstable as the interaction strength increases~\cite{joost_prb_22} which may prevent even relaxation studies in small systems.
\textit{Third}, accurate strong-coupling dynamics require correlation treatments that capture multiple scattering and bound-state formation. Particle-particle and particle-hole $T$-matrix self-energies provide such nonperturbative ladder resummations \cite{joost_prb_20,pavlyukh_photoinduced_2021}, but their practical reach remains constrained by the same cost and stability barriers.
A promising route around explicit rank-four storage are quantum fluctuation concepts, such as stochastic mean-field (SMF) or truncated-Wigner approaches \cite{ayik_stochastic_2008,lacroix_prb14,polkovnikov_quantum_2003,rousse_prb_23, 
schroedter_cmp_22,schroedter_23}.
However, these works developed only weak-coupling closures related to second Born or $GW$ approximations, and their long-time stability is an open question.

In this Letter, we present $\delta$NEGF---a unified stochastic formulation of NEGF theory 
that solves the three problems mentioned above. $\delta$NEGF is constructed such that it preserves positive-semidefiniteness of the relevant density matrices which is the basis for stable solutions. Similar as in SMF, $\delta$NEGF uses a superposition of a finite number $N_{\rm s}$ of mean field trajectories which assures computational efficiency and parallelization. Variation of $N_{\rm s}$ provides an additional knob to balance  accuracy and efficiency. $\delta$NEGF is available for many-body approximations corresponding to $GW$ and $T$-matrix, allowing to fully capture, under nonequilibrium conditions, dynamical screening and strong coupling, respectively \cite{joost_prb_20}. In this Letter, we concentrate on \dTPP{} -- the particle-particle $T$-matrix closure of $\delta$NEGF, which is illustrated for Fermi-Hubbard systems. We demonstrate numerically stable strong-coupling relaxation up to $U/J=20$ and rapid observable convergence with $N_{\rm s}$. Simulations are performed for lattices as large as 10,201 sites. This allows us to capture emergent phenomena, such as correlation-enhanced  anisotropy of expanding clouds of fermions that was not observed before in smaller simulations. The jointly submitted companion article \cite{schroedter_prr_26} includes details on the derivation of $\delta$NEGF, additional closures, such as $GW$ and particle-hole $T$-matrix, initialization of the simulations and sampling, analysis of representability and conservation laws, as well as computation of additional observables and extension to other systems, including those with long-range interactions.

\begin{table*}[t]
\caption{\label{tab:channels}Quantities of the $\delta$NEGF approach, with the correlation function of $\hat G^c$ defining $\bm\chi^c$ in Eq.~\eqref{eq:chi-def}, the mean-field self-energy $\Sigma^{0,c}$ and local pair potential $w^c_{\mathrm{loc}}$ of Eq.~\eqref{eq:g-eom}, the ideal susceptibility $\chi^{0,c}$, and the effective two-particle Hartree--Fock Hamiltonian $\bm{\mathfrak h}^{\mathrm{HF},c}$ of Eq.~\eqref{eq:chi-eom}. Here $h^{\mathrm{HF}}=h+\Sigma^{\mathrm H}+\Sigma^{\mathrm F}$, $w^-_{ijkl}=w_{ijkl}-w_{ijlk}$, $[A\otimes B]_{(ij)(kl)}=A_{ik}B_{jl}$, and $(\Tr_2\bm{A}^c)_{ij}=\sum_k\bm A^c_{(ik)(jk)}$. }
\begin{ruledtabular}
\begin{tabular}{cccccccc}
$c$ & $\mathrm{i}\hbar\hat G^c_{ij}$ & $\bm A^c_{(ij)(kl)}$ & $\alpha_c$ & $\Sigma^{0,c}$ & $w^c_{\mathrm{loc}}$ & $(\mathrm{i}\hbar)^{-1}\chi^{0,c}_{ijkl}(z,z')$ & $\bm{\mathfrak h}^{\mathrm{HF},c}$ \\
\colrule
pp & $\hat a_i\hat a_j$ & $A_{ijkl}$ & $-\mathrm{i}\hbar$ & $0$ & $\phantom{-}\tfrac12\Tr_2\bm w^{-}$ & $\phantom{-}G_{ik}(z,z')\,G_{jl}(z,z')$ & $h^{\mathrm{HF}}\otimes\mathbbm 1+\mathbbm 1\otimes h^{\mathrm{HF}}$ \\
ph & $\hat a_i\hat a^\dagger_j$ & $A_{ilkj}$ & $\phantom{-}\mathrm{i}\hbar$ & $\Sigma^{\mathrm F}$ & $\phantom{-}\tfrac12\Tr_2\bm w$ & $\phantom{-}G_{ik}(z,z')\,G_{jl}(z',z)$ & $h^{\mathrm{HF}}\otimes\mathbbm 1-\mathbbm 1\otimes h^{\mathrm{HF,T}}$ \\
$\overline{\mathrm{ph}}$ & $\hat a_i\hat a^\dagger_j$ & $A_{iljk}$ & $-\mathrm{i}\hbar$ & $\Sigma^{\mathrm H}$ & $-\tfrac12\Tr_2\bm w$ & $-G_{il}(z,z')\,G_{jk}(z',z)$ & $h^{\mathrm{HF}}\otimes\mathbbm 1-\mathbbm 1\otimes h^{\mathrm{HF,T}}$ \\
\end{tabular}
\end{ruledtabular}
\end{table*}

\textit{Theory}---We consider a general fermionic Hamiltonian,
\begin{equation}\label{eq:hamiltonian}
 \hat H(t)=\sum_{ij}h_{ij}(t)\,\hat a^\dagger_i\hat a_j +\frac12\sum_{ijkl}w_{ijkl}(t)\,\hat a^\dagger_i\hat a^\dagger_j\hat a_l\hat a_k,
\end{equation}
with the single-particle contribution $h$ and the pair interaction $w$ in a basis of size $\Nb$. The single-particle dynamics are described by the NEGF $G_{ij}(z,z') =(\mathrm{i}\hbar)^{-1}\langle\mathcal T_{\mathcal C}\{\hat a_i(z)\hat a^\dagger_j(z')\}\rangle$, time ordered on the Keldysh contour $\mathcal{C}$ \cite{keldysh_diagram_1964}, with real-time components $G^{\gtrless}$. On the time diagonal, $G^<$ is related to the single-particle density matrix and obeys the equation \cite{schroedter_prr_26}
\begin{align}
 \mathrm{i}\hbar\partial_tG^<(t) &= [h^{\mathrm{HF}},G^<](t)+I[\mathcal G](t) 
 \label{eq:g-collision}\\
 &= [h^c+w^c_{\mathrm{loc}},G^<](t)+\tfrac12\Tr_2[\bm\chi^{c,\mathrm K},\bm w^c](t),
 \label{eq:g-eom}
\end{align}
with $h^{\mathrm{HF}}=h+\Sigma^{\mathrm H}+\Sigma^{\mathrm F}$. The collision integral $I$ contains all correlation contributions and couples $G^<$ to the correlated part $\mathcal G$ of the two-particle NEGF, giving rise to a hierarchy of equations. Equivalently, it can be expressed in terms of the self-energy, $I[\mathcal G]={\tilde I}[\Sigma]$. Although this closes the hierarchy on the single-particle level, it introduces memory integrals over two-time quantities \cite{kadanoff_quantum_1962,stefanucci_nonequilibrium_2013}, which make the computational cost scale cubically with the number of time steps \cite{schluenzen_prl_20}.
To overcome these problems, $\delta$NEGF uses Eq.~\eqref{eq:g-eom}---an exact reformulation
 of the collision integral in terms of the generalized susceptibilities $\bm\chi^c$ defined below. Note that Eq.~\eqref{eq:g-eom} comprises three cases: the particle-particle, particle-hole and transverse particle-hole two-particle scattering channels, $c\in\{\mathrm{pp},\mathrm{ph},\overline{\mathrm{ph}}\}$, e.g.~\cite{rohringer_diagrammatic_2018}. 
The corresponding channel-dependent definitions are summarized in Tab.~\ref{tab:channels}: a local pair potential, $w^c_{\mathrm{loc}}$, and the 
single-particle energy, $h^c=h+\Sigma^{0,c}$, with a mean field part $\Sigma^{0,c}$. The remaining contributions are contained in $\bm\chi^c$, represented by a rank-four tensor $A\in\mathbb C^{\Nb\times\Nb\times\Nb\times\Nb}$ that is identified with a matrix $\bm A^c\in\mathbb C^{\Nb^2\times\Nb^2}$ \cite{pavlyukh_photoinduced_2021}. 

%
%
The collision terms in Eqs.~\eqref{eq:g-collision} and~\eqref{eq:g-eom} contain contour-ordered products of four field operators that can be arranged in various ways. $\delta$NEGF  uses a novel form that guarantees both, stability and efficiency, as will be demonstrated below. Our starting point are  fluctuations of special field operator products, $\delta\hat G^c=\hat G^c-\langle\hat G^c\rangle$,  specified in Tab.~\ref{tab:channels}, allowing us to write the exact susceptibility as 
\begin{equation}\label{eq:chi-def}
 \bm\chi^{c}_{(ij)(kl)}(z,z') =\alpha_c\big\langle \mathcal{T}_{\mathcal C}\{
 \delta\hat G^c_{ij}(z)\,\delta\hat G^{c\dagger}_{kl}(z')\}\big\rangle\,,
\end{equation}
where Eq.~\eqref{eq:g-eom} involves the real-time component $\bm\chi^{c,\mathrm K}=\bm\chi^{c,>}+\bm\chi^{c,<}$.
The crucial point of the product structure \eqref{eq:chi-def} is that, unlike $\mathcal G$, on the time diagonal, each real-time Keldysh matrix component $\alpha_c^{-1}\bm\chi^{c,X}(t)$, $X\in\{>,<,\mathrm K\}$, is positive semidefinite, being a Gram matrix, for $X=\gtrless$, and a sum of two such matrices, for $X=\mathrm K$. It hence admits a factorization in terms of matrices $\bm{\delta G}^{c,X}(t)\in\mathbb C^{\Nb^2\times\Nb^2}$ such that
\begin{equation}\label{eq:factorization}
 \bm\chi^{c,X}(t) =\alpha_c\,\bm{\delta G}^{c,X}(t)\,\bm{\delta G}^{c,X\dagger}(t),
\end{equation}
which is known for the ground state \cite{mihailovic_excitations_1969} and is extended here to arbitrary nonequilibrium situations.
The time-diagonal susceptibilities correspond to the two-particle, two-hole, and modified particle-hole reduced density matrices, and their positivity is a central $N$-representability condition \cite{garrod_reduction_1964,lackner_propagating_2015}.
The exact dynamics satisfy the aforementioned positivity conditions together with further structural properties, such as trace consistency. On the other hand, it is well known that common many-body approximations, such as HF, $GW$, and $T$-matrix self-energies, generally do not preserve all of them \cite{joost_prb_22}, and violations are often ``repaired'' a posteriori, applying a ``purification'' procedure \cite{lackner_propagating_2015}. 
In contrast, 
\dNEGF{} constructs approximations that have built-in positive semidefiniteness of $\alpha_c^{-1}\bm\chi^{c,X}$, accepting, as a trade-off,  a reduced level of self-consistency \cite{schroedter_prr_26}.

The equation of motion for the time-diagonal susceptibility  is obtained from the channel-dependent Bethe--Salpeter equation (BSE) for the aforementioned self-energy approximations \cite{rohringer_diagrammatic_2018,pavlyukh_photoinduced_2021} by neglecting contributions from the collision integral $I$ \eqref{eq:g-collision}, 
 resulting in
\begin{equation}\label{eq:chi-eom}
 \mathrm{i}\hbar\partial_t\bm\chi^{c,X}(t) =\bm{\mathfrak {h}}^{c}(t)\,\bm\chi^{c,X}(t) -\bm\chi^{c,X}(t)\,\bm{\mathfrak{ h}}^{c\dagger}(t),
\end{equation}
with the effective two-particle Hamiltonian $\bm{\mathfrak {h}}^c=\bm{\mathfrak {h}}^{\mathrm{HF},c}+\mathrm{i}\hbar\,\bm\chi^{0,c,\Delta}\bm w^c$.  Here, $\bm{\mathfrak {h}}^{\mathrm{HF},c}$ is the effective two-particle Hartree--Fock Hamiltonian of Tab.~\ref{tab:channels}, and the second term, with the spectral component $\bm\chi^{0,c,\Delta}=\bm\chi^{0,c,>}-\bm\chi^{0,c,<}$ of the ideal susceptibility, describes the channel-specific ladder or screening physics.


Equation \eqref{eq:chi-eom} which is consistent with the factorization \eqref{eq:factorization} 
not only provides the basis for numerically stable propagation
but is also the starting point for a highly efficient formulation of the dynamics in terms of an equation for the factors $\bm{\delta G}$:
\begin{equation}\label{eq:factor-eom}
 \mathrm{i}\hbar\partial_t\bm{\delta G}^{c,X}(t) =\bm{\mathfrak{ h}}^{c}(t)\,\bm{\delta G}^{c,X}(t)\,.
\end{equation}
Thus the computation of the correlated two-particle quantity $\bm{\chi}^{c,X}(t)$ is reduced to propagating the single-particle quantity $\bm{\delta G}^{c,X}(t)$, that obeys a linear Hartree-Fock-like equation \eqref{eq:factor-eom}.
Finally, to realize this concept we represent the fluctuation matrix via an ensemble of realizations, 
 $\bm{\delta G}^{c,X}_{(ij),(n)} \rightarrow \{\delta G_{ij}^{c,X,(n)}\}$, 
that are 
propagated in parallel according to Eq.~\eqref{eq:factor-eom}.
 The collision term in Eq.~\eqref{eq:g-eom} follows as a contraction of the two factors $\bm{\delta G}^{c,X}$, so that the rank-four susceptibility is never constructed or stored.

The computational cost of \dNEGF{} is determined by the factorization~\eqref{eq:factorization}. Since Eq.~\eqref{eq:factor-eom} is rank conserving, the ensemble size is fixed once, at the initial time $t_0$, and during the dynamics no truncation or resampling occurs. While an exact factorization requires $N^{c,X}_\mathrm{r} = \mathrm{rank}\, \bm{\chi}^{c,X}(t_0)\leq \Nb^2$ realizations, in all relevant cases, approximate factorizations with $\Ns\ll N_\mathrm{r}^{c,X}$ are sufficient and
 \Ns{} then acts as a systematic convergence parameter that separates the compression from the diagrammatic approximation. A particularly efficient approach is stochastic sampling. Using $\Ns$ Gaussian random matrices with covariance $\alpha_c^{-1}\bm\chi^{c,X}(t_0)/\Ns$ allows for an efficient reconstruction of $\bm\chi^{c,X}(t_0)$, with a statistical error $\propto\Ns^{-1/2}$.
For the observables considered here, the required \Ns{} was found to be essentially independent of the system size.
The \dNEGF{} approach thereby retains the time-linear scaling of the G1--G2 scheme \cite{schluenzen_prl_20}, while replacing the $\mathcal O(\Nb^4)$ storage of $\mathcal G$ by $\mathcal O(\Ns\Nb^2)$ and reducing the runtime from $\mathcal O(\Nb^4\Nt)$ to $\mathcal O(\Ns\Nb^2\Nt)$, for the Hubbard model, and from $\mathcal O(\Nb^6\Nt)$ to $\mathcal O(\Ns\Nb^4\Nt)$, for a general basis with a factorized interaction tensor.

\textit{Numerical results}---We test both accuracy and numerical stability for the Fermi--Hubbard Hamiltonian $ \hat H=-J\sum_{\langle\mathfrak i,\mathfrak j\rangle,\sigma}
 \hat a^\dagger_{\mathfrak i\sigma}\hat a_{\mathfrak j\sigma}
 +U\sum_{\mathfrak i}\hat n_{\mathfrak i\uparrow}
                         \hat n_{\mathfrak i\downarrow}$.
Quench dynamics in the Hubbard model provide a well-studied
setting for exploring relaxation and thermalization
\cite{eckstein_thermalization_2009,enss_lightcone_2012} and benchmarking nonequilibrium
many-body methods~\cite{schluenzen_prb17,joost_quenching_2026}.

\begin{figure}[t]
  \centering
  \includegraphics[width=\linewidth]{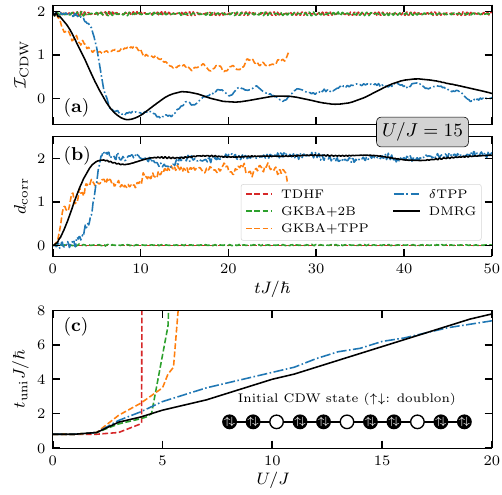}
  \caption{\label{fig:stability}Strong-coupling benchmark for melting of an   11-site charge-density wave. (a) Density imbalance $\mathcal{I}_{\rm CDW}$ and (b) total correlated  double occupation $d_\mathrm{corr}$ at $U/J=15$, comparing $\delta$TPP, DMRG, TDHF, and HF-GKBA with  2B and TPP self-energies. The GKBA+TPP simulation breaks down near $tJ/\hbar=27$.
  (c) First zero-crossing time $t_{\mathrm{uni}}$ of $\mathcal{I}_{\rm CDW}$ versus $U$. Inset shows the initial state.
}
\end{figure}

We first consider in Fig.~\ref{fig:stability} the melting of an 11-site charge-density
wave with two doubly occupied sites followed by an empty
site [Fig.~\ref{fig:stability}(c), inset].
This initially uncorrelated state tests how two-particle
correlations evolve as a strongly inhomogeneous density
distribution relaxes.
Its melting is monitored through the density imbalance $ \mathcal I_{\mathrm{CDW}}(t)=
{|\mathcal O|}^{-1}\sum_{\mathfrak i\in\mathcal O}n_{\mathfrak i}(t)
 -{|\mathcal U|}^{-1}\sum_{\mathfrak i\in\mathcal U}n_{\mathfrak i}(t)$,
where $\mathcal O$ and $\mathcal U$ denote initially occupied and empty
sites, respectively, and through the total correlated double occupation,
$d_{\mathrm{corr}}=\sum_{\mathfrak i}d_{\mathfrak i}^{\mathrm{corr}}$, with
$d_{\mathfrak i}^{\mathrm{corr}}
=d_{\mathfrak i}-n_{\mathfrak i\uparrow}n_{\mathfrak i\downarrow}$.
Here $d_{\mathfrak i}=\langle\hat n_{\mathfrak i\uparrow}
\hat n_{\mathfrak i\downarrow}\rangle$,
$n_{\mathfrak i\sigma}=\langle\hat n_{\mathfrak i\sigma}\rangle$, and
$n_{\mathfrak i}=\sum_\sigma n_{\mathfrak i\sigma}$.

At $U/J=15$, the density-matrix renormalization-group (DMRG)
reference, computed with TeNPy~\cite{white_dmrg_1992,TeNPy_2024},
shows the initial imbalance decaying through zero and
subsequently oscillating, accompanied by the build-up of
correlated double occupation [Fig.~\ref{fig:stability}(a,b)].
We characterize the melting by $t_{\mathrm{uni}}$, the first
zero crossing of $\mathcal I_{\mathrm{CDW}}$.
Its increase with $U$ quantifies the slowing of relaxation
[Fig.~\ref{fig:stability}(c)].
Time-dependent Hartree--Fock (TDHF) and HF-GKBA with a
second-Born self-energy (GKBA+2B) instead largely retain
the initial $\mathcal I_{\mathrm{CDW}}$ and
$d_{\mathrm{corr}}$.
HF-GKBA with the particle-particle $T$ matrix (GKBA+TPP)
initiates relaxation but develops substantial deviations
before becoming unstable near $tJ/\hbar=27$.
In contrast, \dTPP{} remains numerically stable through
$tJ/\hbar=50$ and captures both the CDW melting and the
magnitude of the generated correlations. Remarkably, \dTPP{} closely matches the melting times $t_{\mathrm{uni}}$ of DMRG 
up to $U/J=20$ while all other methods start to fail around $U/J=5$ [Fig.~\ref{fig:stability}(c)].

\begin{figure}[t]
  \centering
  \includegraphics[width=\linewidth]{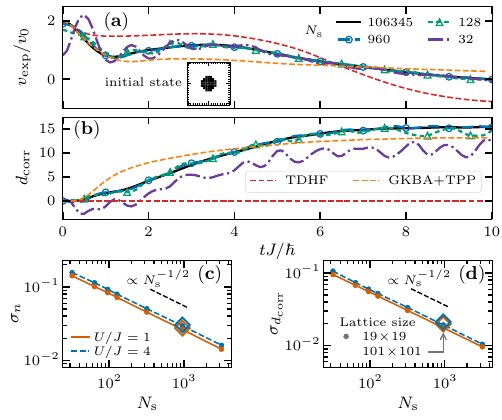}
  \caption{\label{fig:sampling}
Sampling convergence for expansion from a doubly occupied circular distribution of 74 particles on a $19\times19$ lattice at $U/J=4$.
(a) Expansion velocity, in units of $v_0=aJ/\hbar$, and (b) correlated double occupation, comparing \dTPP{} at different
$\Ns$ with TDHF and GKBA+TPP. Black curves: full-rank reference ($\Ns=106{,}345$). Inset: initial state.
(c,d) RMS local density and correlated-double-occupation errors for $19\times19$ (circles) and $101\times101$ (diamonds) at $U/J=1,4$.
Both diagnostics average over sites and $0<tJ/\hbar\leq10$. Black dashed lines indicate $\Ns^{-1/2}$ scaling.
}
\end{figure}

We next test how strongly the fluctuation representation can be
compressed while retaining the correlated dynamics. We consider
expansion from a doubly occupied circular distribution containing 74 particles on
a $19\times19$ lattice at $U/J=4$ [Fig.~\ref{fig:sampling}(a), inset]. A full-rank \dTPP{} calculation
with $106{,}345$ samples provides the reference for sampling errors.
Figure~\ref{fig:sampling}(a,b) shows the expansion velocity
$v_{\mathrm{exp}}(t)= \frac{\mathrm{d}}{\mathrm{d}t}\sqrt{R^2(t)-R^2(0)}$,
where $R^2$ is the density-weighted mean-square distance from the
cloud center, and the total correlated double occupation
$d_{\mathrm{corr}}$.
With only $\Ns=960$, roughly $110$ times fewer samples, both observables closely follow the full-rank
result. The convergence is observable dependent: even $32$ samples
capture the main expansion-velocity trend, despite early-time
fluctuations, whereas the buildup of correlated double occupation
remains substantially underestimated.

Panels (c,d) quantify the local density and correlated-double-occupation
errors against the full-rank reference at $U/J=1,4$.
Their root-mean-square (RMS) values, averaged over sites and
$0<tJ/\hbar\leq10$, decrease approximately as $\Ns^{-1/2}$.
Remarkably, symmetry-based sampling-noise estimates for $101\times101$ are comparable in magnitude to the $19\times19$ reference errors at the same $\Ns=960$, despite a roughly $28$-fold increase in the number of sites.

\begin{figure}[t]
  \centering
  \includegraphics[width=\linewidth]{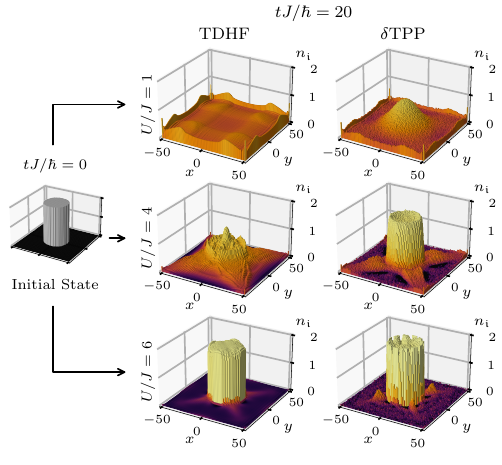}
  \caption{\label{fig:large} Expansion of 2514 particles on a $101\times101$ Hubbard lattice starting from a doubly occupied distribution (far left). Density profiles at $tJ/\hbar=20$ compare TDHF (left column) and \dTPP{} (with $\Ns=960$ samples, right column) for $U/J=1 ,4, 6$, from top to bottom.}
\end{figure}

We next examine how correlations reshape the expansion of 2514 fermions released from a doubly occupied disk on a $101\times 101$ lattice [Fig.~\ref{fig:large}].
At all three couplings ($U/J=1,4,6$), \dTPP{} predicts slower expansion than TDHF, consistent with the interaction-induced slowdown reported previously~\cite{schneider_fermionic_2012,schluenzen_prb16,schluenzen_prb17}. The difference is most pronounced at $U/J=4$, where \dTPP{} retains a dense circular rim around a depleted interior. Strikingly, the cloud expands much faster along the lattice diagonals ($v^\times_{\mathrm{exp}}$) than along the axes ($v^+_{\mathrm{exp}}$).

%
\begin{figure}[t]
  \centering
  \includegraphics[width=\linewidth]{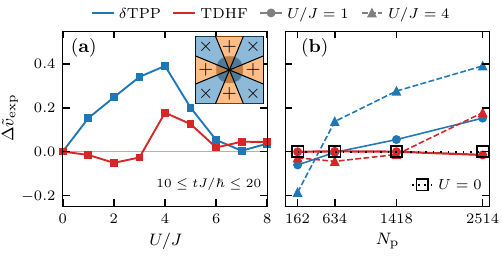}
  \caption{\label{fig:anisotropy} Interaction-induced expansion anisotropy $\Delta\tilde v_{\mathrm{exp}}$ on a $101\times101$ Hubbard lattice 
  versus (a) interaction strength for $N_{\mathrm p}=2514$ and (b) vs. particle number at $U/J=1,4$, comparing TDHF and \dTPP{} with $\Ns=960$ samples. Open squares: noninteracting propagation. Expansion rates are averaged over $10\leq tJ/\hbar\leq20$ in the axial ($+$) and diagonal ($\times$) sectors (see inset).}
\end{figure}

Figure~\ref{fig:anisotropy} quantifies this anisotropy through the normalized expansion-velocity difference
$\Delta\tilde v_{\mathrm{exp}}(U)
=v^\times_{\mathrm{exp}}(U)/
v^\times_{\mathrm{exp}}(0)
-v^+_{\mathrm{exp}}(U)/
v^+_{\mathrm{exp}}(0)$.
 The rates are fitted slopes of
 $\mathcal R_\alpha(t)=
 [\langle r^2\rangle_\alpha(t)-\langle r^2\rangle_\alpha(0)]^{1/2}$
 averaged over $10\leq tJ/\hbar\leq20$, 
 within the axial ($+$) or diagonal ($\times$)
 sectors 
 [see inset of Fig.~\ref{fig:anisotropy}(a)].
%
For $N_{\mathrm p}=2514$, $\Delta\tilde v_{\mathrm{exp}}(U)$ peaks near $U/J=4$, and the  \dTPP{} value is
more than twice the TDHF value 
[panel (a)]. Interestingly, around $U/J=4$,
$\Delta\tilde v_{\mathrm{exp}}$
increases markedly with the
initial cloud size [panel (b)] and vanishes for systems containing only a few hundred particles, which is why this effect was not observed before.

The origin of this anisotropy is a combined effect of
lattice geometry, density gradients, and dynamical correlations.
The square-lattice dispersion,
$\varepsilon_{\mathbf k}=-2J[\cos(k_xa)+\cos(k_ya)]$,
already makes free expansion direction dependent.
Density gradients can further inhibit outward hopping through
the Hartree potential $V_{\mathrm H,i}=Un_i/2$, explaining the weak anisotropy already observed in TDHF.
In correlated fermionic expansion, doublons spread more slowly than
the cloud as a whole, as found in one-dimensional quantum
distillation~\cite{heidrich_meisner_distillation_2009} and in smaller
two-dimensional clouds at $U/J=4$~\cite{schluenzen_prb16}. Here, this slow doublon
spreading helps to form and sustain the dense rim in \dTPP{}.
By maintaining the Hartree energy mismatch across the cloud edge for
longer, the rim amplifies the suppression of axial expansion compared to TDHF.

%
Self-trapping and diagonal-favored
expansion were previously observed in bosonic lattices
\cite{reinhard_self_trapping_2013,rigol_PhysRevA.88.031606}.
Here, we uncover a similar effect for fermionic expansion. 
This anisotropy should be observable in experiments with cold fermionic atoms as a direction dependence of transport properties, such as
particle and energy currents.

In summary, we have presented \dNEGF{} -- a stochastic NEGF approach -- and demonstrated its remarkable capabilities: being constructed via tensor products of fluctuations, $\delta G$, it preserves positive-semidefiniteness of the relevant density matrices which is the basis for stable solutions. Using particle-particle $T$-matrix self-energies, the dynamics of strongly correlated systems with $U/J$ up to 20 become feasible. Further, since \dNEGF{} avoids the propagation of two-particle quantities, 
the storage problem of NEGF methods, including the HF-GKBA and the G1--G2 scheme, is solved, giving access to 
inhomogeneous systems with $10,000$ sites -- two orders of magnitude larger than current state of the art simulations, e.g., \cite{borkowski_pss_22,pavlyukh_time-linear_2022,Brezinova2024,joost_prr_25}. This allows one to resolve the scale of the correlation length, of heterogeneities, such as domain walls or vortices, but also emergent effects. As an example we reported an anisotropy in the expansion of quenched fermions that was not observed in earlier simulations due to size limitations.
%

We stress that \dNEGF{} is not restricted to TPP self-energies but allows one to treat also dynamical screening and excitonic effects, using $GW$ and particle-hole $T$-matrix self-energies, respectively, cf. Tab.~\ref{tab:channels} and Ref.~\cite{schroedter_prr_26}.
Further, \dNEGF{} dramatically increases the scope of time-dependent physical observables: small modifications of the factors $\delta G$ yield, in addition to the density autocorrelation function \eqref{eq:chi-def}, also the current, velocity or field autocorrelation functions and, via Green-Kubo relations, important transport and optical properties, such as the electrical conductivity and diffusion coefficient 
\cite{schroedter_prr_26}.
Finally, combining \dNEGF{} with the recently developed real-time Dyson expansion~\cite{Reeves_PRL_2024,Reeves_JCTC_2025,Blommel_PRB_2026,schroedter_prb_26} offers a promising route to correlated nonequilibrium single-particle spectra.

Taken together, these advances open the way to accurate real-time simulations of large, strongly correlated finite quantum systems and the emergent phenomena that arise on experimentally relevant length scales.


\begin{acknowledgments}
We acknowledge valuable comments by Tim Kalsberger and Christopher Makait.
This work has been supported by the Deutsche Forschungsgemeinschaft (DFG,
German Research Foundation) through Projects No.~440395346 and No.~464370560 and
 by high-performance computing resources at
the Kiel University Computing Centre.

\end{acknowledgments}

\section*{Data Availability Statement}

The numerical data and software supporting the findings of this study are not
currently deposited in a public repository but are available from the
corresponding author upon reasonable request.

\bibliography{references,mb-ref-2}

\end{document}